\documentclass[english]{lni}

\usepackage{booktabs}
\usepackage{float}
\usepackage{tikz}
\usetikzlibrary{arrows.meta}
\usepackage{subcaption}
\usepackage{leanlisting}
\leansidesetup{basicstyle=\ttfamily\footnotesize}
\leankeywords{SELECT, FROM, WHERE, int, string}

\newcommand{\sparagraph}[1]{\vspace{1mm}\noindent {\bf #1}}
\newcommand{\secref}[1]{\S\ref{#1}}
\newcommand{\jobl}{\textsc{JOBlight}}
\newcommand{\system}{\textsc{LeanDB}}

\usepackage{tikz}

\DeclareRobustCommand{\paneltag}[2][base]{%
  \tikz[baseline=(char.#1)]{%
    \node[draw,circle,
          inner sep=0pt,
          outer sep=0pt,
          minimum size=11pt,
          text height=5pt,
          text depth=0pt,
          line width=0.4pt] (char) {\scriptsize\textbf{#2}};
  }%
}

\newsavebox{\panelcodebox}

\newlength{\panelinset}
\newlength{\paneldivider}
\newlength{\panelgutter}
\newlength{\panelrulewidth}

\leansidesetup{
    xleftmargin=5pt,
    xrightmargin=0pt,
    framexleftmargin=0pt,
    framexrightmargin=0pt,
    linewidth=\linewidth
}

\begin{document}

\title[LeanDB]{LeanDB: Verifying Synthesized Query Engines With Lean}

\author[1]{Alexandru Oltean}{andrei-alexandru.oltean@unibuc.ro}{}
\author[2]{Mihail Stoian}{mihail.stoian@utn.de}{}
\author[1]{Cristian Rusu}{cristian.rusu@unibuc.ro}{}
\author[2]{Andreas Kipf}{andreas.kipf@utn.de}{}

\DeclareRobustCommand{\sharedemails}[3]{%
  \{\href{mailto:#1@#3}{#1}, \href{mailto:#2@#3}{#2}\}@#3%
}

\csdef{@emailsandorcids1}{%
  \sharedemails{andrei-alexandru.oltean}{cristian.rusu}{unibuc.ro}}
\csdef{@emailsandorcids2}{%
  \sharedemails{mihail.stoian}{andreas.kipf}{utn.de}}

\affil[1]{University of Bucharest, Romania}
\affil[2]{University of Technology Nuremberg, Germany}
\maketitle

\begin{abstract}
Recent work uses LLMs to synthesize query engines for SQL workloads, with substantial speedups over general-purpose query engines like DuckDB and Umbra. The question of their correctness with respect to a formal semantics of relational calculus has been less explored. We present ongoing work to formally verify the correctness of LLM-generated database query engines in Lean. We formalize a relational calculus as a first-order query language over finite domains and use its semantics as a declarative specification of SQL query behavior. Our generated engine code is written in Rust, and we make use of Aeneas to perform functional extraction of Rust into monadic Lean programs. By introducing an abstraction relation between Rust's representation of the database and first-order models, we are able to employ Aeneas' WP-style calculus to prove refinement between (i) the extracted Rust code and (ii) its first-order declarative spec. Preliminary results indicate that agentic tools make the automation of these Lean proofs feasible. The resulting pipeline amounts to a form of translation-validation of Rust: for the fragment of SQL that we target, we obtain Rust-level proofs of functional correctness, which further imply termination and panic freedom.
\end{abstract}
\begin{keywords}
relational engine synthesis \and formal methods 
\end{keywords}

\section{Introduction}

Over the last few decades, we have been writing general-purpose systems that work on \emph{any} SQL query. With the rise of coding agents that, backed by powerful large language models, emit high-performance code at almost no cost, we have witnessed proposals for \emph{bespoke} engines, that is, engines that are optimized to minimize query latency for a given workload~\cite{bespoke-olap, gendb, jetstream}, yielding substantial speedups over general-purpose engines across various benchmarks. However, code written by either agents or humans \emph{may} contain errors, either at the implementation level or at the SQL semantics level (i.e., it may fail to satisfy the SQL query's specification). Notably, the evaluation in SQLStorm~\cite[Tab.~4]{sqlstorm} highlights this fact by showing that, for several thousand queries, even the outputs of three different general-purpose systems can differ. The database community has thus started to look into verification. Two recent approaches~\cite{jetstream-v, gendb-v} tackle this problem using Verus, an SMT-based program verifier for Rust that statically proves that executable code satisfies a provided formal specification~\cite{verus}. Intriguingly enough, the first proposal for a verified general-purpose database system goes back to a POPL'10 paper~\cite{popl-paper}, where the authors implemented and verified the system in Coq using the Ynot extension~\cite{ynot}, then extracted its implementation to OCaml. 


\sparagraph{Contributions.} In this work, we consider an alternative approach that allows the verification of synthesized Rust query engines against a specification in the relational model. This follows the spirit of previous work~\cite{hottsql, benzaken} on formalizing SQL, relational algebra, and the relational calculus, which shows that specifying query languages in a proof assistant allows greater flexibility in verification than SMT-based tools. This includes reasoning about query equivalence, query compilers, and the formalization of theoretical results. We therefore propose to verify synthesized engines in the same kind of framework. To validate our approach for an initial prototype, we target the \texttt{SELECT-FROM-WHERE} fragment of SQL, using set semantics and lacking \texttt{NULL}s, and a corresponding first-order relational calculus. Our contributions are (1) a Lean model of relational calculus for the targeted fragment of SQL, (2) a method to obtain end-to-end correctness proofs for Rust query engines, and (3) agent-written proofs for the Rust implementations of \jobl{}~\cite{mscn} queries. Our framework is available at \texttt{https://github.com/alexoltean61/leandb}.

\section{The Specification Language}\label{sec:spec}

For the ground semantical truth, our aim is to formulate \textit{interpretable} specifications expressed directly in terms of the relational model. For an initial exploration, we target the \texttt{SELECT-FROM-WHERE} subset of SQL, specified by a variant of first-order relational calculus. Fig.~\ref{fig:example-query} shows an example query expressed in both SQL syntax and textbook-style set-builder notation (the query follows the well-known IMDb schema~\cite{job}). Both are valid Lean code snippets in our formalization, and they elaborate to the same first-order query.

\begin{figure}[htbp]

\setlength{\paneldivider}{0.40\linewidth}

\setbox\panelcodebox=\hbox to \linewidth{%
\begin{minipage}[t]{\dimexpr\paneldivider-\panelgutter\relax}
\begin{leanside}[]
def q_sql : Query :=
  sql ⟦
    SELECT
      t.imdb_id,
      ci.person_id
    FROM CastInfo ci, Title t
    WHERE t.id = ci.movie_id
  ⟧
\end{leanside}
\end{minipage}%
\kern\panelgutter
{\color{gray!60}\vrule width \panelrulewidth}%
\kern\panelgutter
\begin{minipage}[t]{\dimexpr\linewidth-\paneldivider-\panelrulewidth-\panelgutter\relax}
\begin{leanside}[]
def q_fol : Query := {{
 (t.imdb_id, ci.person_id) |
 CastInfo(..., ci.person_id, ci.movie_id, ...) ∧
 Title(t.id, ..., t.imdb_id, ...) ∧
 t.id = ci.movie_id
}}
\end{leanside}
\end{minipage}%
}

\noindent\usebox{\panelcodebox}%
\llap{%
  \raisebox{\dimexpr\ht\panelcodebox-6.5pt\relax}[0pt][0pt]{%
    \hbox to \linewidth{%
      \hbox to \paneldivider{%
        \hfil
        \paneltag{A}%
        \kern\panelinset
      }%
      \kern\panelrulewidth
      \hfil
      \paneltag{B}%
      \kern\panelinset
    }%
  }%
}\par

\caption{Example query in \paneltag{A} SQL and
\paneltag{B} set-builder syntax
(``\texttt{...}'' marks elided variable names).}
\label{fig:example-query}
\end{figure}

Fig.~\ref{fig:syntax} shows the basic syntactic definitions for the query language. A schema specifies finitely many relation names, and the names and types of their attributes. Since attributes can be either integers or strings, the resulting calculus is two-sorted. Formulas are relational atoms, equalities and integer comparisons, closed under implication and falsity, from which we derive conjunction and negation. We employ earlier work \cite{msphml} to ensure formulas are \textit{schema-aware}, thereby ensuring the Lean type-checker rejects relational atoms or attributes not provided by the schema. Note that the language is quantifier-free: implicitly, queries are existentially quantified over their free variables.

\begin{figure}[htbp]
\begin{minipage}[t]{0.47\linewidth}
\begin{leanside}
inductive DBSort | integer | string
def DBSort.domain : DBSort → Type
  | .integer => ℤ | .string => String
structure Attribute where
  (attrName : String) (sort : DBSort)
abbrev FV (_ : DBSort) := String
abbrev Var := Σ s, FV s
inductive TermL : List DBSort → Type
    where
  | const : s.domain → TermL [s]
  | fvar  : FV s → TermL [s]
  | cons  : TermL [s₁] → TermL (s₂ :: ss)
      → TermL (s₁ :: s₂ :: ss)
abbrev Term (s : DBSort) : Type := TermL [s]
\end{leanside}
\end{minipage}\hfill
\begin{minipage}[t]{0.52\linewidth}
\begin{leanside}
class Schema where
  Rel : Type
  [fintype : Fintype Rel]
  attrs : Rel → List Attribute
abbrev Schema.sorts [S : Schema] (R : S.Rel) :=
  (S.attrs R).map (·.sort)
inductive Form where
  | rel : (R : S.Rel) → TermL (S.sorts R) → Form
  | equal : Term s → Term s → Form
  | lt : Term .integer → Term .integer → Form
  | impl : Form → Form → Form | bot : Form
structure Query where
  (form : Form) (vars : List Var)
\end{leanside}
\end{minipage}
\caption{Sorted schemas, terms, formulas and queries.}\label{fig:syntax}
\end{figure}

We interpret this language over a \textit{set-based}, \textit{active-domain} semantics (Fig.~\ref{fig:semantics}). A database holds a finite set of tuples for each relation name in the schema. The active domain \leaninline|adom φ D| is a finite set holding the constants of \leaninline|φ| and the values in \leaninline|D|. An assignment for formula \leaninline|φ| over database \leaninline|D| maps the free variables of \leaninline|φ| to \leaninline|adom φ D|. On this basis, the output of a query is defined as the set of tuples obtained by evaluating the query's variables through satisfying assignments. Since query outputs are finite sets and satisfaction is decidable, this allows the specification language to be executable (if inefficiently so, at the moment).

\begin{figure}[htbp]
\begin{minipage}[t]{0.48\linewidth}
\begin{leanside}
abbrev DBTuple : List DBSort → Type
  | [] => Unit | [s] => s.domain
  | s :: ss  => s.domain × DBTuple ss
abbrev Relation (sorts : List DBSort) :=
  Finset (DBTuple sorts)
structure Database [S : Schema] where
  fact : (R : S.Rel) →
        Relation (S.sorts R)
def Form.sat (D : Database)
    (η : Assignment) : Form → Prop
  | equal t₁ t₂ =>
        η.evalT t₁ = η.evalT t₂
  | lt t₁ t₂    =>
        η.evalT t₁ < η.evalT t₂
  | rel R ts    =>
        η.evalT ts ∈ D.fact R
  | impl φ ψ    =>
        φ.sat D η → ψ.sat D η
  | bot         =>
        False
\end{leanside}
\end{minipage}\hfill
\begin{minipage}[t]{0.51\linewidth}
\begin{leanside}
abbrev Assignment :=
  @Finmap Var (fun ⟨s, _⟩ => s.domain)
def adom (φ : Form) (D : Database) :
  Finset (Σ s, s.domain) := ...
structure AssignmentFor (φ : Form)
    (D : Database) where
  eta  : Assignment
  hDom : eta.keys = φ.fv
  hIm  : ∀ var ∈ φ.fv,
    ⟨_, eta.eval var.2⟩ ∈ adom φ D
def DBTuple.satQuery (q : Query) (D : Database)
    (tup : DBTuple <| sorts q) : Prop :=
  ∃ η : AssignmentFor q.form D,
    q.form.sat D η ∧ η.eta.evalVars q.vars = tup
def Query.output (q : Query) (D : Database) :
    Relation <| sorts q :=
  { tup | tup.satQuery q D }.toFinset
\end{leanside}
\end{minipage}
\caption{Databases, satisfaction over the active domain, and query output (``\texttt{...}'' marks an elided body).}\label{fig:semantics}
\end{figure}

\section{Query Engine Verification}\label{sec:framework}

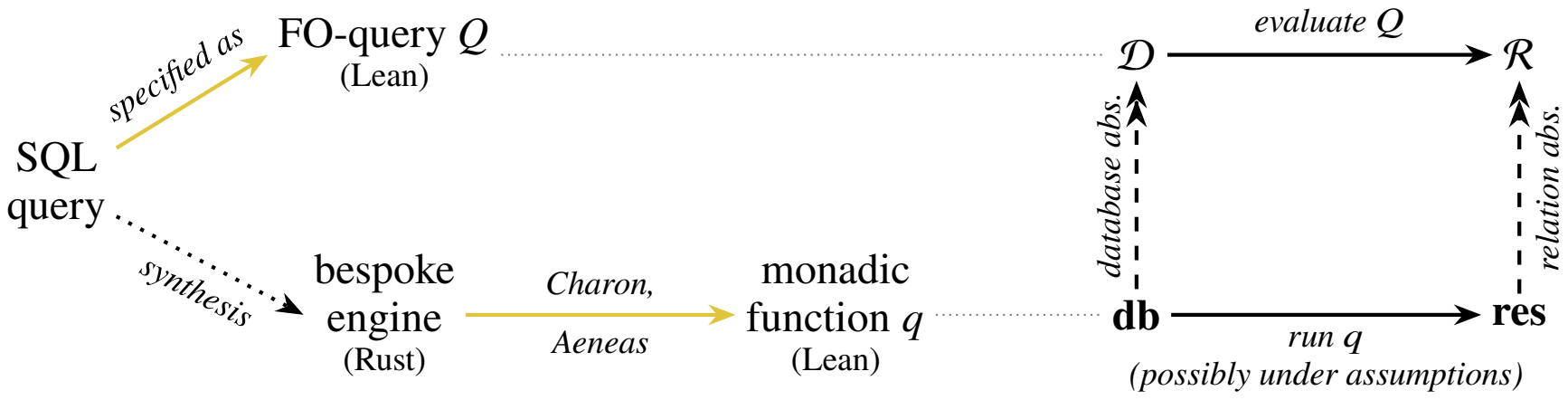
\begin{figure}[H]
\centering
\begin{tikzpicture}[
    >={Stealth[length=2mm]},
    every node/.style={font=\small, align=center, inner sep=2pt},
    lbl/.style={font=\scriptsize\itshape, inner sep=3pt},
    abstraction/.style={dashed, -{Stealth[length=2mm, sep=-0.6mm] Stealth[length=2mm]}},
    link/.style={densely dotted, gray},
    pipe/.style={draw=yellow!80!orange!85!black, thick},
    sq/.style={draw=black, thick},
  ]
  \node (sql) at (0,0.95)   {SQL\\query};
  \node (fo)  at (2.4,1.9)  {FO-query $Q$\\[-2pt]{\scriptsize (Lean)}};
  \node (eng) at (2.4,0)    {bespoke\\engine\\[-2pt]{\scriptsize (Rust)}};
  \node (fn)  at (5.7,0)    {monadic\\function $q$\\[-2pt]{\scriptsize (Lean)}};
  \draw[->, pipe] (sql) -- node[lbl, above, sloped] {specified as}  (fo.west);
  \draw[->, dotted, thick] (sql) -- node[lbl, below, sloped] {synthesis} (eng.west);
  \draw[->, pipe] (eng) -- node[lbl, above] {Charon,} node[lbl, below] {Aeneas} (fn);
  \node (D)   at (7.9,1.9)  {$\mathcal{D}$};
  \node (R)   at (10.7,1.9) {$\mathcal{R}$};
  \node (db)  at (7.9,0)    {\textbf{db}};
  \node (res) at (10.7,0)   {\textbf{res}};
  \draw[->, sq] (D)  -- node[lbl, above] {evaluate $Q$} (R);
  \draw[->, sq] (db) -- node[lbl, below] {run $q$\\ (possibly under assumptions)}      (res);
  \draw[abstraction, sq] (db)  -- node[lbl, above, sloped] {database abs.} (D);
  \draw[abstraction, sq] (res) -- node[lbl, below, sloped] {relation abs.} (R);
  \draw[link] (fo) -- (D);
  \draw[link] (fn) -- (db);
\end{tikzpicture}
\caption{Aeneas extracts the synthesized Rust engine to an equivalent Lean function $q$. The specification for $q$ is given as a first-order query $Q$. Vertical arrows in the diagram on the right are abstraction functions: Rust-extracted database \textbf{db} and result vector \textbf{res} are mapped to FO-database $\mathcal{D}$ and relation $\mathcal{R}$, respectively. The engine is correct if the diagram commutes. Yellow arrows are trusted transformations.}\label{fig:overview}
\end{figure}

Our approach to engine verification is illustrated in Fig.~\ref{fig:overview}. We assume engine code is provided to us in Rust. Using Aeneas~\cite{aeneas}, we extract the Rust code as Lean data structures and functions in the \leaninline|Result| monad. The extracted code serves as input to the verification pipeline.

We bridge between Aeneas-extracted data structures and the tuples, relations, and databases of section \secref{sec:spec} using \textit{abstraction functions}, denoted with the symbol \leaninline|↟|. They erase part of the computational structure that Aeneas types hold (e.g., explicit bounds for Rust \rustinline|i32|'s or \rustinline|Vec|'s) and map them into their abstract, purely relational counterparts. In particular, abstraction removes \textit{order} and \textit{multiplicity} from Rust \rustinline|Vec|'s, projecting them onto Lean \leaninline|Finset|'s, as required by our set-semantical notion of relations (Fig.~\ref{fig:semantics}). A consequence is that we make no distinction between Rust implementations that return arbitrarily permuted or duplicated versions of the same result set.

The commutative property of Fig.~\ref{fig:overview} is then expressed as a Lean proposition in Aeneas' specification syntax: \leaninline|(q db) ⦃ res => ↟res = Q.output ↟db ⦄|. This states that, on input \leaninline|db|, extracted query \leaninline|q| terminates without a panic, and its computed result \leaninline|res| is abstracted to the output of FO-query \leaninline|Q| on the abstracted \leaninline|db|. The end-to-end theorems may impose additional assumptions on \leaninline|db| in order to derive the required specification; e.g., key constraints or bounds check assumptions. Although this is not currently enforced, such assumptions should be verified by the engine at runtime. This is in order to ensure that the conditions under which the correctness statement has been verified in Lean also apply to the instantiated database. Fig.~\ref{fig:aeneas} shows an example nested-loop query and the statement of its correctness proof that we manually verified, assuming a primary key constraint. The specification corresponds to the one shown earlier in Fig.~\ref{fig:example-query}.

\begin{figure}[htbp]

\setlength{\paneldivider}{0.46\linewidth}

\noindent\hbox to \linewidth{%
\begin{minipage}[t]{\dimexpr\paneldivider-\panelgutter\relax}
\begin{rustside}
pub fn get_title(db: &Db, idx: i32)
    -> Option<&Title> {
  for i in 0..db.titles.len() {
    let t = &db.titles[i];
    if t.id == idx {
      return Some(t);
    }
  }
  return None;
}

pub fn q(db: &Db) -> Vec<Q> {
  let mut res: Vec<Q> = Vec::new();
  for i in 0..db.cast_infos.len() {
    let ci = &db.cast_infos[i];
    match get_title(db, ci.movie_id) {
      Some(t) => res.push(Q {
        t_imdb_id: t.imdb_id,
        ci_person_id: ci.person_id
      }),
      None => (),
    }
  }
  res
}
\end{rustside}
\end{minipage}%
\kern\panelgutter
{\color{gray!60}\vrule width \panelrulewidth}%
\kern\panelgutter
\begin{minipage}[t]{\dimexpr\linewidth-\paneldivider-\panelrulewidth-\panelgutter\relax}
\begin{leanside}
def get_title (db : Db) (idx : Std.I32) : Result (Option Title) := ...
def q_loop.body (v : Vec CastInfo)
    (v1 : Vec Title) (iter : Range Usize)
    (res : Vec Q) : Result (ControlFlow
      (Range Usize × Vec Q) (Vec Q)) := do
  let (o, iter1) ← IteratorRange.next StepUsize iter
  match o with
  | none => ok (done res)
  | some i =>
    let ci ← Vec.index (slice.index.SliceIndexUsizeSlice CastInfo) v i
    let o1 ← get_title { cast_infos := v, titles := v1 } ci.movie_id
    match o1 with
    | none => ok (cont (iter1, res))
    | some t =>
      let res1 ← Vec.push res ({
         t_imdb_id := t.imdb_id,
         ci_person_id := ci.person_id
       } : Q1)
      ok (cont (iter1, res1))
def q (db : Db) : Result (Vec Q) := do
  loop (fun (iter1, res1) =>
    q_loop.body db.cast_infos db.titles iter1 res1) ({ start := 0#usize, «end» := Vec.len db.cast_infos }, (Vec.new Q))
\end{leanside}
\end{minipage}%
}\par

\nointerlineskip
\hbox to \linewidth{%
  \hbox to \paneldivider{%
    \hfil
    \vbox{\hbox{\paneltag{A}}\kern\panelinset}%
    \kern\panelinset
  }%
  {\color{gray!60}\vrule width \panelrulewidth}%
  \hfil
  \vbox{\hbox{\paneltag{B}}\kern\panelinset}%
  \kern\panelinset
}

\nointerlineskip
{\color{gray!60}\hrule height 0.4pt}
\smallskip

\noindent
\begin{minipage}{\linewidth}
\begin{leanside}
theorem q_sat_spec (db : Db)
  (hPk : ∀ t₁ ∈ db.titles.val, ∀ t₂ ∈ db.titles.val, t₁.id = t₂.id → t₁ = t₂) :
    (q db) ⦃ res => ↟res = q_sql.output ↟db ⦄ := by ...
\end{leanside}
\end{minipage}\par

\nointerlineskip
\hbox to \linewidth{%
  \hfil
  \vbox{\hbox{\paneltag{C}}\kern\panelinset}%
  \kern\panelinset
}

\caption{\paneltag{A} Rust engine code for the example query,
\paneltag{B} the monadic code that Aeneas extracts, and
\paneltag{C} the correctness theorem, conditional over a primary key constraint.
Elided code and the proof are marked with ``\texttt{...}''.}
\label{fig:aeneas}
\end{figure}

\section{Evaluation}\label{sec:evaluation}

\sparagraph{Setup.} We evaluate our approach on \textsc{JOBlight}~\cite{mscn}, a benchmark based on the IMDb dataset~\cite{job}. To accommodate the current specification's limitations on aggregation and SQL's three-valued logic, we replace \texttt{SELECT COUNT(*)} with a projection on the primary keys of all tables in each query, as to ensure unique input rows, and remove \texttt{title} rows where \texttt{production\_year} is \texttt{NULL}. We use Codex CLI with GPT-6.2 Sol (medium reasoning effort) to synthesize query implementations in Rust 1.98.1. DuckDB v1.5.2~\cite{duckdb} serves as our general-purpose query engine baseline. We use Charon 0.1.247~\cite{charon},\footnote{We use commit \texttt{e68dadd} of \url{https://github.com/AeneasVerif/charon}.} Aeneas~\cite{charon},\footnote{We use commit \texttt{7a7f187} of \url{https://github.com/AeneasVerif/aeneas}.} and Lean 4.31.0~\cite{lean}. Since the single-threaded query implementations work with in-memory tables, we replicate this behavior in DuckDB by starting a non-persistent database.\footnote{This is DuckDB's ``\texttt{:memory:}`` mode.} All experiments run on an Intel Xeon Gold 5318Y CPU processor with 128 GB DDR4 main memory, running Ubuntu 24.04.

\begin{table*}
  \centering
  \caption{We show (a) the speedups achieved by the synthesized Rust implementations over single-threaded in-memory DuckDB and (b) the overhead of the proof framework, including estimated OpenAI API costs, on selected \textsc{JOBlight} queries that join different numbers of tables.}
  \label{tab:joblight-speedup-proof}
  \setlength{\tabcolsep}{4pt}
  \begin{tabular}{@{}lrrrrr@{}}
    \toprule
    Query & \#Tables & Speedup & Extraction [s] & Proof agent [s] & Cost [USD] \\
    \midrule
    Q30 & 3 & \(2.89\times\) & 7.00 & 375.91 & 1.37 \\
    Q46 & 4 & \(1.90\times\) & 9.76 & 882.41 & 2.65 \\
    Q61 & 5 & \(2.64\times\) & 16.77 & 1095.41 & 2.23 \\
    \bottomrule
  \end{tabular}
\end{table*}

\sparagraph{Results.} We chose queries with varying number of tables that had a relatively small output size but were slow on DuckDB (hence, most of their runtime was spent on query execution itself). We let Codex synthesize optimized code for these queries using semi-join reduction~\cite{semi-join-reduction}. We prompted it to refine each implementation until it outperformed DuckDB and, more importantly, could be extracted via Aeneas.\footnote{Our goal in this work is to show that it is indeed possible to prove the correctness of relatively performant Rust implementations of SQL queries. For details on \emph{how} to synthesize efficient query implementations, we refer the reader to prior work on synthesized engines~\cite{bespoke-olap, gendb}.} Tab.~\ref{tab:joblight-speedup-proof} shows the speedups achieved by the Rust implementations and the time taken by \system{}, with separate timings for code extraction and the proof agent. We also report the OpenAI API cost of each proof.

Notably, proof time increases with the number of tables, owing to the additional (intermediate) theorems that need to be proven. This suggests that one should look into building blocks that the proof agent can reuse. While negligible compared with the \emph{current} proof times, the time required for code extraction may become significant as proof generation gets faster, making a case for optimizing the extraction tools as well.

\section{Further Work}\label{sec:conclusion}

We showed that synthesized Rust implementations can be formally verified against a first-order declarative specification of SQL. Notably, we showed that, currently, the proof, written by a coding agent, is the most expensive within our framework.

Our specification language has no aggregates and uses set semantics, while the original \jobl{} queries need bag semantics and aggregates. Furthermore, we need a technique for automatic stepwise refinement of implementations, to give less latitude to agents writing proofs. Another direction is to verify parallel query implementations. Notably, concurrent separation logic~\cite{separation-logic} provides a way to reason about how workers access shared state.\footnote{Aeneas is currently being extended with separation logic.} We hope this work encourages researchers in databases and formal verification to extend the Lean specification and improve Aeneas support for query engine verification.

\printbibliography

@inproceedings{msphml,
  author    = {Alexandru Oltean and Bogdan Macovei and Ioana Leuștean},
  title     = {Formalizing a Many-Sorted Hybrid Polyadic Modal Logic in Lean},
  booktitle = {Proceedings of the 26th Conference on Logic for Programming, Artificial Intelligence, and Reasoning},
  editor    = {Erika Ábrahám and Nikolaj Bjørner and Michael Rawson},
  series    = {EPiC Series in Computing},
  volume    = {112},
  publisher = {EasyChair},
  bibsource = {EasyChair, https://easychair.org},
  issn      = {2398-7340},
  url       = {/publications/paper/GnVW},
  doi       = {10.29007/w6q5},
  pages     = {548-565},
  year      = {2026}}

@Article{verus,
  author  = {Lattuada, Andrea and Hance, Travis and Cho, Chanhee and Brun, Matthias and Subasinghe, Isitha and Zhou, Yi and Howell, Jon and Parno, Bryan and Hawblitzel, Chris},
  title   = {{Verus: Verifying {Rust} Programs using Linear Ghost Types}},
  journal = {Proc. ACM Program. Lang.},
  volume  = {7},
  number  = {OOPSLA1},
  year    = {2023},
}

@article{bespoke-olap,
  author       = {Johannes Wehrstein and
                  Timo Eckmann and
                  Matthias Jasny and
                  Carsten Binnig},
  title        = {{Bespoke {OLAP:} Synthesizing Workload-Specific One-size-fits-one Database
                  Engines}},
  journal      = {Proc. {VLDB} Endow.},
  volume       = {19},
  number       = {11},
  pages        = {3759--3771},
  year         = {2026},
  url          = {https://www.vldb.org/pvldb/vol19/p3759-wehrstein.pdf},
  bibsource    = {dblp computer science bibliography, https://dblp.org}
}

@inproceedings{mscn,
  author       = {Andreas Kipf and
                  Thomas Kipf and
                  Bernhard Radke and
                  Viktor Leis and
                  Peter Boncz and
                  Alfons Kemper},
  title        = {{Learned Cardinalities: Estimating Correlated Joins with Deep Learning}},
  booktitle    = {9th Biennial Conference on Innovative Data Systems Research, {CIDR}
                  2019, Asilomar, CA, USA, January 13-16, 2019, Online Proceedings},
  publisher    = {www.cidrdb.org},
  year         = {2019},
  url          = {https://vldb.org/cidrdb/2019/learned-cardinalities-estimating-correlated-joins-with-deep-learning.html},
  bibsource    = {dblp computer science bibliography, https://dblp.org}
}

@article{job,
  author       = {Viktor Leis and
                  Andrey Gubichev and
                  Atanas Mirchev and
                  Peter Boncz and
                  Alfons Kemper and
                  Thomas Neumann},
  title        = {{How Good Are Query Optimizers, Really?}},
  journal      = {Proc. {VLDB} Endow.},
  volume       = {9},
  number       = {3},
  pages        = {204--215},
  year         = {2015},
  url          = {http://www.vldb.org/pvldb/vol9/p204-leis.pdf},
  doi          = {10.14778/2850583.2850594},
  bibsource    = {dblp computer science bibliography, https://dblp.org}
}

@inproceedings{duckdb,
  author       = {Mark Raasveldt and
                  Hannes M{\"{u}}hleisen},
  editor       = {Peter Boncz and
                  Stefan Manegold and
                  Anastasia Ailamaki and
                  Amol Deshpande and
                  Tim Kraska},
  title        = {{DuckDB: an Embeddable Analytical Database}},
  booktitle    = {Proceedings of the 2019 International Conference on Management of
                  Data, {SIGMOD} Conference 2019, Amsterdam, The Netherlands, June 30
                  - July 5, 2019},
  pages        = {1981--1984},
  publisher    = {{ACM}},
  year         = {2019},
  url          = {https://doi.org/10.1145/3299869.3320212},
  doi          = {10.1145/3299869.3320212},
  bibsource    = {dblp computer science bibliography, https://dblp.org}
}

@inproceedings{charon,
  author       = {Son Ho and
                  Guillaume Boisseau and
                  Lucas Franceschino and
                  Yoann Prak and
                  Aymeric Fromherz and
                  Jonathan Protzenko},
  editor       = {Ruzica Piskac and
                  Zvonimir Rakamaric},
  title        = {{Charon: An Analysis Framework for Rust}},
  booktitle    = {Computer Aided Verification - 37th International Conference, {CAV}
                  2025, Zagreb, Croatia, July 23-25, 2025, Proceedings, Part {IV}},
  series       = {Lecture Notes in Computer Science},
  volume       = {15934},
  pages        = {377--391},
  publisher    = {Springer},
  year         = {2025},
  url          = {https://doi.org/10.1007/978-3-031-98685-7\_18},
  doi          = {10.1007/978-3-031-98685-7\_18},
  bibsource    = {dblp computer science bibliography, https://dblp.org}
}

@article{aeneas,
  author       = {Son Ho and
                  Jonathan Protzenko},
  title        = {{Aeneas: Rust verification by functional translation}},
  journal      = {Proc. {ACM} Program. Lang.},
  volume       = {6},
  number       = {{ICFP}},
  pages        = {711--741},
  year         = {2022},
  url          = {https://doi.org/10.1145/3547647},
  doi          = {10.1145/3547647},
  bibsource    = {dblp computer science bibliography, https://dblp.org}
}

@inproceedings{lean,
  title = {{The Lean 4 Theorem Prover and Programming Language}},
  author = {de Moura, Leonardo and Ullrich, Sebastian},
  year = {2021},
  isbn = {978-3-030-79875-8},
  publisher = {Springer-Verlag},
  address = {Berlin, Heidelberg},
  url = {https://doi.org/10.1007/978-3-030-79876-5_37},
  doi = {10.1007/978-3-030-79876-5_37},
  booktitle = {Automated Deduction – CADE 28: 28th International Conference on Automated Deduction, Virtual Event, July 12–15, 2021, Proceedings},
  pages = {625–635},
  numpages = {11}
}

@article{gendb,
  author       = {Jiale Lao and
                  Immanuel Trummer},
  title        = {{GenDB: The Next Generation of Query Processing - Synthesized, Not
                  Engineered}},
  journal      = {CoRR},
  volume       = {abs/2603.02081},
  year         = {2026},
  url          = {https://doi.org/10.48550/arXiv.2603.02081},
  doi          = {10.48550/ARXIV.2603.02081},
  eprinttype   = {arXiv},
  eprint       = {2603.02081},
  bibsource    = {dblp computer science bibliography, https://dblp.org}
}

@misc{gendb-v,
      title={{GenDB-V: AI-Generated and Formally Verified Database Systems}}, 
      author={Jiale Lao and Immanuel Trummer},
      year={2026},
      eprint={2611.02779},
      archivePrefix={arXiv},
      primaryClass={cs.DB},
      url={https://arxiv.org/abs/2611.02779}, 
}

@article{jetstream,
  author       = {Akhilesh Balasingam and
                  Amadou Ngom and
                  Geoffrey X. Yu and
                  Tim Kraska},
  title        = {{JetStream: Generating Query Accelerators for Existing Database Systems}},
  journal      = {CoRR},
  volume       = {abs/2608.22476},
  year         = {2026},
  url          = {https://doi.org/10.48550/arXiv.2608.22476},
  doi          = {10.48550/ARXIV.2608.22476},
  eprinttype   = {arXiv},
  eprint       = {2608.22476},
  bibsource    = {dblp computer science bibliography, https://dblp.org}
}

@misc{jetstream-v,
      title={{JetStream: Generating Verified Query Accelerators for Existing Database Systems}}, 
      author={Akhilesh Balasingam and Amadou Ngom and Geoffrey X. Yu and Tim Kraska},
      year={2026},
      eprint={2610.20527},
      archivePrefix={arXiv},
      primaryClass={cs.DB},
      url={https://arxiv.org/abs/2610.20527}, 
}

@article{sqlstorm,
  author       = {Tobias Schmidt and
                  Viktor Leis and
                  Peter Boncz and
                  Thomas Neumann},
  title        = {{SQLStorm: Taking Database Benchmarking into the {LLM} Era}},
  journal      = {Proc. {VLDB} Endow.},
  volume       = {18},
  number       = {11},
  pages        = {4144--4157},
  year         = {2025},
  url          = {https://www.vldb.org/pvldb/vol18/p4144-schmidt.pdf},
  doi          = {10.14778/3749646.3749683},
  bibsource    = {dblp computer science bibliography, https://dblp.org}
}

@inproceedings{semi-join-reduction,
  author       = {Konrad Stocker and
                  Donald Kossmann and
                  Reinhard Braumandl and
                  Alfons Kemper},
  editor       = {Dimitrios Georgakopoulos and
                  Alexander Buchmann},
  title        = {{Integrating Semi-Join-Reducers into State of the Art Query Processors}},
  booktitle    = {Proceedings of the 17th International Conference on Data Engineering,
                  April 2-6, 2001, Heidelberg, Germany},
  pages        = {575--584},
  publisher    = {{IEEE} Computer Society},
  year         = {2001},
  url          = {https://doi.org/10.1109/ICDE.2001.914872},
  doi          = {10.1109/ICDE.2001.914872},
  bibsource    = {dblp computer science bibliography, https://dblp.org}
}

@article{hottsql,
  title={{HoTTSQL: Proving Query Rewrites with Univalent SQL Semantics}},
  author={Chu, Shumo and Weitz, Konstantin and Cheung, Alvin and Suciu, Dan},
  journal={ACM SIGPLAN Notices},
  volume={52},
  number={6},
  pages={510--524},
  year={2017},
  publisher={ACM, New York, NY, USA}
}

@inproceedings{benzaken,
  title={{A Coq Mechanised Formal Semantics for Realistic SQL Queries: Formally Reconciling SQL and Bag Relational algebra}},
  author={Benzaken, V{\'e}ronique and Contejean, Evelyne},
  booktitle={Proceedings of the 8th ACM SIGPLAN International Conference on Certified Programs and Proofs},
  pages={249--261},
  year={2019}
}

@inproceedings{popl-paper,
  author       = {J. Gregory Malecha and
                  Greg Morrisett and
                  Avraham Shinnar and
                  Ryan Wisnesky},
  editor       = {Manuel V. Hermenegildo and
                  Jens Palsberg},
  title        = {{Toward a verified relational database management system}},
  booktitle    = {Proceedings of the 37th {ACM} {SIGPLAN-SIGACT} Symposium on Principles
                  of Programming Languages, {POPL} 2010, Madrid, Spain, January 17-23,
                  2010},
  pages        = {237--248},
  publisher    = {{ACM}},
  year         = {2010},
  url          = {https://doi.org/10.1145/1706299.1706329},
  doi          = {10.1145/1706299.1706329},
  bibsource    = {dblp computer science bibliography, https://dblp.org}
}

@inproceedings{ynot,
  author       = {Aleksandar Nanevski and
                  Greg Morrisett and
                  Avraham Shinnar and
                  Paul Govereau and
                  Lars Birkedal},
  editor       = {James Hook and
                  Peter Thiemann},
  title        = {{Ynot: dependent types for imperative programs}},
  booktitle    = {Proceeding of the 13th {ACM} {SIGPLAN} international conference on
                  Functional programming, {ICFP} 2008, Victoria, BC, Canada, September
                  20-28, 2008},
  pages        = {229--240},
  publisher    = {{ACM}},
  year         = {2008},
  url          = {https://doi.org/10.1145/1411204.1411237},
  doi          = {10.1145/1411204.1411237},
  bibsource    = {dblp computer science bibliography, https://dblp.org}
}

@article{separation-logic,
  author  = {Brookes, Stephen and O'Hearn, Peter W.},
  title   = {{Concurrent Separation Logic}},
  journal = {ACM SIGLOG News},
  year    = {2016},
  volume  = {3},
  number  = {3},
  pages   = {47--65},
  doi     = {10.1145/2984450.2984457}
}

\end{document}